\documentclass[sigconf,screen,nonacm]{acmart}
\usepackage{booktabs,tabularx,array,amsmath,listings}
\usepackage[nospread,noshrink]{flushend}
\makeatletter
\@ACM@balancefalse
\makeatother
\definecolor{GSBlue}{HTML}{0072B2}
\definecolor{GSGreen}{HTML}{00876C}
\definecolor{GSInk}{HTML}{1D2939}
\renewcommand\footnotetextcopyrightpermission[1]{}
\setcopyright{none}
\acmDOI{}\acmISBN{}\acmConference{}{}{}\acmYear{2026}
\hypersetup{colorlinks=true,linkcolor=GSBlue,citecolor=GSBlue,urlcolor=GSBlue}
\newcolumntype{Y}{>{\raggedright\arraybackslash}X}
\newcommand{\code}[1]{\texttt{#1}}
\graphicspath{{figures/}}
\title[GazeSync: Screen Interaction and Multi-Source Eye Tracking]{GazeSync: Reproducible Synchronization of Screen Interaction and Multi-Source Eye Tracking}
\author{Yaxiong Lei}
\affiliation{\institution{University of St Andrews and University of Essex}\city{St Andrews / Colchester}\country{United Kingdom}}
\author{Shijing He}
\affiliation{\institution{King's College London}\city{London}\country{United Kingdom}}
\author{Xinya Gong}
\affiliation{\institution{University of St Andrews}\city{St Andrews}\country{United Kingdom}}
\author{Juan Ye}
\affiliation{\institution{University of St Andrews}\city{St Andrews}\country{United Kingdom}}
\authorsaddresses{}

\begin{document}
\begin{abstract}
Moving, zooming and rotating visual content change the relationship between
screen gaze and the underlying stimulus. Delayed gaze samples must therefore be
associated with the content transform at capture. We extend GazeSync into a
standalone Python and TypeScript framework for reconstructing content-relative
gaze during desktop and mobile manipulation of images, fixed-layout text and
grouped content. It supports 2D points of gaze, 3D eye-origin rays, and independent
monocular or binocular streams. Mouse, keyboard and touch controls combine
translation, scaling and rotation within a common content coordinate system.
The framework separates capture, input, presentation and receipt time, records
the applied transform, and retains eye identity, geometry, uncertainty and
missing data for replay. SDK-independent adapters preserve source cadence and
confidence semantics. A reproducible synthetic matrix comprises 78 rate/context
configurations and eight combined-motion configurations, totaling 113,586
observations across 30--240\,Hz displays, 30--2,000\,Hz gaze and nine initial
viewport sizes. Both implementations select the reference capture frame in every
case; maximum cross-language viewport disagreement is $4.55\times10^{-13}$
logical pixels. The implementation, structured diagnostics and replay tools are
distributed through GitHub for instrumenting research applications.
\end{abstract}
\begin{teaserfigure}
\includegraphics[width=\textwidth]{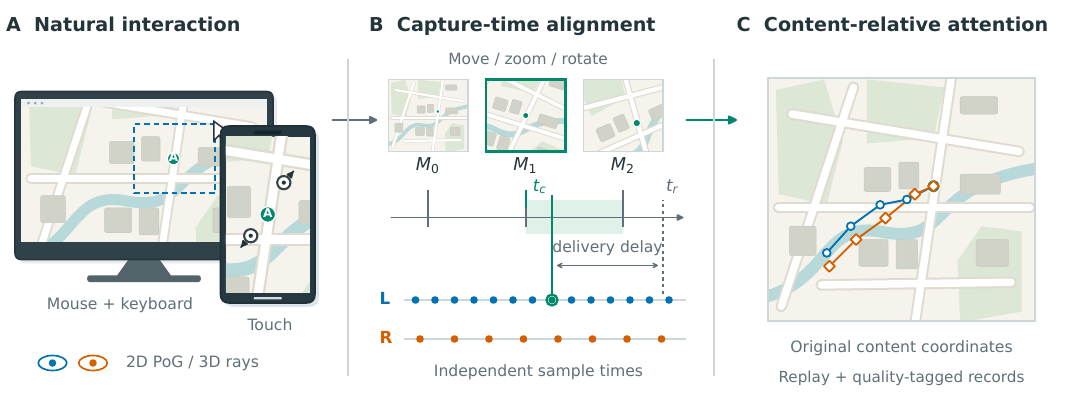}
\caption{GazeSync reconstructs attention during content translation, scaling and rotation. (A) Desktop and mobile views change through mouse, keyboard and touch input. (B) Each eye retains independent timestamps; the transformed state at capture, $M_1$, is selected despite later delivery. (C) Gaze is reconstructed on the original content, with raw records and quality decisions retained. The map views and sample paths are schematic.}
\Description{Three panels show a desktop monitor and pinch gesture on a phone; translated, scaled and rotated map views with separate left/right samples and delayed receipt; and two independent sample paths reconstructed on the original map.}
\label{fig:architecture}
\end{teaserfigure}
\maketitle

\section{Introduction}
A person zooms into a map landmark, rotates the map, drags it, and then resets the view. A
screen-coordinate gaze point can refer to different content locations
during that sequence. A delayed tracker callback adds another ambiguity: the
view visible when the callback is handled may differ from the view at exposure.
On a phone, simultaneous finger movement and changing display pose introduce
further spatial dependencies. Researchers need to distinguish these effects
before interpreting a trace as attention to a particular feature.

The original GazeSync introduced mobile gaze and image-transform logging with
content-relative reconstruction~\cite{gazesync}. Within the broader mobile-gaze
pipeline of sensing, estimation and interaction reviewed by
Lei et al.~\cite{leisurvey}, this extension addresses the association of gaze
observations with rendered content. It defines how a renderer and heterogeneous
gaze sources exchange timing, geometry and validity, then provides matching
Python and TypeScript implementations. Researchers integrate the framework into
their application and supply its input events, rendered states and gaze samples.

We contribute a capture-time synchronization contract for moving, zooming and
rotating visual content, with matching implementations that retain independent
eye channels, explicit geometry and source provenance.
A deterministic simulation suite, cross-language conformance checks and replay
make reconstruction decisions reproducible. Source adapters and structured
diagnostics support integration with gaze models and hardware trackers.
This report documents implementation 0.5.3 and recording schema 2.1.

\section{Background and scope}
\subsection{Relationship to the original GazeSync}
The prior system used a Flutter/iOS application with an on-device gaze SDK and
local logging server. Its callback pairing and nearest-state merge used a
50\,ms tolerance. A three-participant formative study illustrated both useful
content-relative reconstruction and calibration or compound-transform
limitations~\cite{gazesync}. The present implementation develops the temporal
and geometric contracts behind that reconstruction.

The extension replaces the platform-specific merging assumption with explicit
presentation intervals, source clocks and quality decisions. It adds desktop
interaction, combined translation/scaling/rotation controls, independent eye
identity, metric ray projection, reusable adapters and a common record format
across languages. Table~\ref{tab:scope} summarizes
the implemented contracts and their verification.

\begin{table}[t]
\caption{Implemented contracts and verification methods.}
\label{tab:scope}\small
\begin{tabularx}{\columnwidth}{@{}p{.20\columnwidth}Y@{}}
\toprule
\textbf{Layer} & \textbf{Contract and evidence} \\
\midrule
\textbf{Interaction} & Move, zoom, rotate and reset via mouse, keyboard and touch; box zoom.\newline \emph{Evidence:} gesture and browser regressions. \\
\addlinespace[3pt]
\textbf{Signals} & 2D PoG, 3D rays and direction-only records; independent or combined eyes.\newline \emph{Evidence:} analytic and source fixtures. \\
\addlinespace[3pt]
\textbf{Alignment} & Capture-time presentation history, uncertainty and quality flags.\newline \emph{Evidence:} conformance and exact replay. \\
\addlinespace[3pt]
\textbf{Integration} & SDK-independent model and tracker records.\newline \emph{Evidence:} synthetic protocol fixtures. \\
\addlinespace[3pt]
\textbf{Distribution} & Python and TypeScript, zero runtime dependencies.\newline \emph{Evidence:} clean package installations. \\
\bottomrule
\end{tabularx}
\end{table}

\subsection{Interaction and synchronization systems}
Gaze-supported pan and zoom has been investigated as an interaction technique,
including combining gaze with other input modalities~\cite{stellmach}.
DynamicRead evaluated gaze-based scrolling for handheld reading in sitting and
walking conditions, finding differences in the techniques' robustness under
mobility~\cite{dynamicread}. Our
instrumentation records manual interaction and gaze as separate streams. A
person may inspect a landmark while it moves, look at a stable screen location
while dragging, or shift attention ahead of the next action. These scenarios
motivate the attention policies used in the simulation.

Lab Streaming Layer provides timestamped multimodal streams and network clock
synchronization~\cite{lsl}. Such infrastructure can supply a transport or clock
estimate to a GazeSync host. GazeSync uses the supplied clock mapping to select
the rendered content state, reconstruct coordinates and identify ambiguous
associations. Device-specific data contracts also matter: Tobii display coordinates and metric user
coordinates differ from Pupil scene-camera coordinates~\cite{tobii,pupil}.
Adapters make these coordinate and timestamp conversions explicit.

\section{Design requirements}
\paragraph{Record what changed on screen.}
Mouse, keyboard and touch events express intent. A renderer can coalesce many
inputs into one display update or animate a single command across several
frames. We record input events for explanation and presentation snapshots for
reconstruction. A snapshot includes surface, layout epoch, content identity,
viewport dimensions, the rendered affine matrix, timing provenance and optional
registered display geometry. Layout changes and suspension are observable events.

\paragraph{Respect independent measurements.}
A binocular tracker can lose one eye, sample eyes at different times, or expose a
fused output with different semantics. The record retains \code{left},
\code{right}, \code{combined} or \code{unknown} identity. Separate observations
retain their timestamps and validity. Independent and combined channels remain
distinct, with validity stored separately from scalar confidence.

\paragraph{Keep disagreement visible.}
Missing history, uncertain clocks, incompatible coordinates and invalid samples
must remain inspectable. A seemingly smooth trace can conceal an acquisition
error. Raw data and quality flags are retained alongside derived coordinates;
blinks and gaps break a plotted trace. Acquisition rates and quality thresholds
are configurable for each study.

\paragraph{Keep adaptation local and testable.}
The synchronization core depends on neither a hardware SDK nor a learned model.
Adapters convert explicit records at the edge, while a single finite-JSON
contract carries the result. This permits hardware or inference changes without
changing the content-reconstruction rules. Cross-language fixtures check that
Python analysis and TypeScript acquisition interpret the same record consistently.

\section{Temporal reconstruction}
\subsection{Four event times and a clock epoch}
We distinguish input time $t_i$, presentation time $t_p$, source capture time
$t_s$ and session receipt time $t_r$. A frozen mapping for clock epoch $e$ converts
source time to session capture time:
\begin{equation}
 t_c=b_e+r_e(t_s-a_e),
 \label{eq:clock}
\end{equation}
where $a_e$ and $b_e$ are corresponding anchors and $r_e$ is the clock-rate ratio.
Canonical times are monotonic milliseconds. Browser timing follows the monotonic
clock model of High Resolution Time~\cite{hrtime}; an epoch wall clock cannot be
substituted without a measured mapping.

The host supplies clock uncertainty and optional drift uncertainty. The latter
grows with distance from the anchor; conversion also includes a conservative
floating-point term. A revised fit or source restart requires a new epoch.
These engineering bounds describe the host's clock calibration. Receipt-only
sources remain recordable but are excluded from capture-time attention analysis.

\subsection{Presentation intervals and ordering}
For the surface-specific history $\mathcal H_s$, alignment selects
\begin{equation}
 j^*=\operatorname*{arg\,max}_{j\in\mathcal H_s:\,t^p_j\leq t_c}
       (t^p_j,\mathrm{sequence}_j).
 \label{eq:selection}
\end{equation}
The last submitted snapshot wins a timestamp tie; superseded equal-time
snapshots have no presentation interval and do not create temporal ambiguity.
Each effective snapshot persists until its successor. Geometry is not interpolated through an unobserved animation,
reset or content replacement. The host must record every relevant intermediate
rendered state, or explicitly assert change-only presentation logging.

A call to \code{flush(h)} is a watermark: it declares that all presentations
through $h$ have already been submitted. Insertion at or before that watermark
is rejected. Samples normally wait for the greater of the configured reorder
window and maximum accepted clock uncertainty. Ready samples are sorted by
capture time within each flush. Later arrivals remain identifiable even when
retained history permits valid offline reconstruction. Impossible future times
and excessive uncertainty are quarantined promptly, preventing indefinite
pending-buffer growth.

The interval $[t_c-u_c,t_c+u_c]$ is checked against visual changes. If it crosses a
relevant change, the output is marked ambiguous. Boundaries that repeat identical
geometry do not create false ambiguity. Histories are indexed per surface;
retention preserves the newest state of each active surface, so frequent updates
on one display do not evict another display's only state. A required older state
may still expire, producing an explicit history flag.

\begin{figure*}[t]
\includegraphics[width=\textwidth]{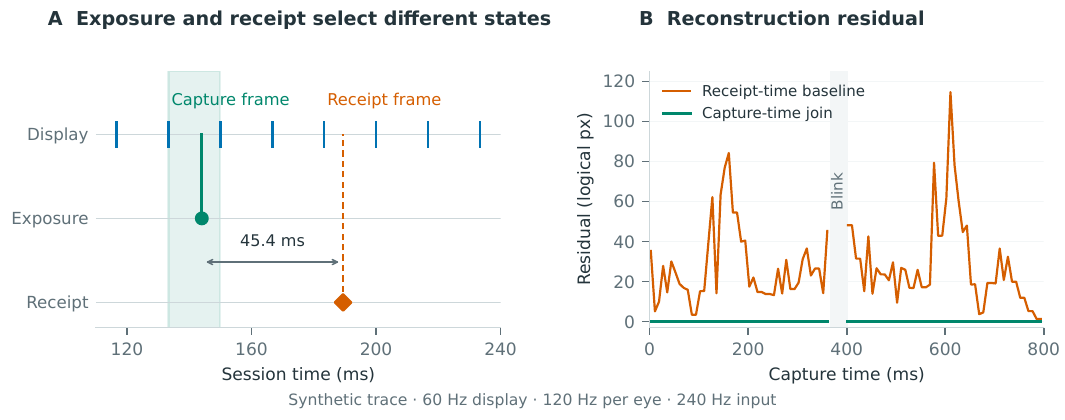}
\caption{Observed timing in the representative synthetic trace. (A) Capture and receipt fall in different presentation intervals. (B) Receipt-time association introduces reconstruction residuals during manipulation; capture-time residuals remain at numerical scale. The blank interval denotes a simulated blink.}
\Description{A three-lane timing diagram distinguishes display, exposure and receipt, separated by 45.4 milliseconds. The adjacent measured residual trace shows the receipt-time baseline and capture-time reconstruction, with a gap at the simulated blink.}
\label{fig:timing}
\end{figure*}

\subsection{Why timing errors become spatial errors}
For a viewport observation $p_V$ and rendered matrix $M(t)$, content gaze is
$M(t)^{-1}\widetilde p_V$. Away from discontinuities, a small timing displacement
$\Delta t$ yields a first-order spatial error proportional to
\begin{equation}
 \left\|\frac{d M(t)^{-1}}{dt}\widetilde p_V\right\|\,|\Delta t|.
\end{equation}
Fast zoom, rotation or translation can therefore amplify a modest delivery delay. At a
reset or layout discontinuity this derivative approximation does not apply;
the correct presentation interval must be selected explicitly.
Figure~\ref{fig:timing} illustrates this mechanism with known synthetic timing.
The receipt-time baseline isolates the effect of selecting the view at delivery
rather than at capture.

\section{Spatial reconstruction and eye identity}
\subsection{Named frames and distinct origins}
We use column vectors and write $T_{BA}$ for a change of coordinates from frame
$A$ to frame $B$. Each 3D observation and plane carries a \code{frameId} referring
to a calibrated frame with a documented origin, axis directions, handedness,
units and time reference. Table~\ref{tab:origins} lists these conventions.

\begin{table*}[t]
\caption{Coordinate origins and conventions. Eye labels are anatomical. The optical-camera axes shown here are an explicit example; each vendor frame requires its documented conversion.}
\label{tab:origins}\small
\begin{tabularx}{\textwidth}{@{}p{.15\textwidth}p{.34\textwidth}Y@{}}
\toprule
\textbf{Frame} & \textbf{Origin} & \textbf{Convention and units} \\
\midrule
\textbf{Camera} $C$ & Optical centre of the calibrated camera & Example: $+x$ image-right, $+y$ down, $+z$ forward; metres. \\
\addlinespace[2pt]
\textbf{Eye} $E_L,E_R$ & Each measured eye centre & Eye-local zero requires a measured transform into $C$ or $W$; metres. \\
\addlinespace[2pt]
\textbf{Reference} $W$ & A fixed, documented host reference & Here: active-display centre at the reference pose; metres. \\
\addlinespace[2pt]
\textbf{Screen} $S$ & Active rectangle's top-left, excluding bezel & Right $u$, down $v$, normal $u\times v$; metres. \\
\midrule
\textbf{Image} & Pixel origin specified by image calibration & The principal point $(c_x,c_y)$ is distinct from the optical centre; image pixels. \\
\addlinespace[2pt]
\textbf{Display} $D$ & Full active display's top-left & Axes follow the current display orientation; logical pixels. \\
\addlinespace[2pt]
\textbf{Viewport} $V$ & Stimulus region's top-left, at $(l,t)$ in $D$ & Parallel display/viewport axes for the offset mapping; logical pixels. \\
\addlinespace[2pt]
\textbf{Content} $I$ & Intrinsic origin of the untransformed content & The recorded matrix $M$ maps $I$ to $V$; content units. \\
\bottomrule
\end{tabularx}
\end{table*}

The camera's optical centre differs from its image principal point, which is an
intrinsic calibration parameter. A gaze ray's origin is the measured eye centre
expressed in the chosen frame, generally not that frame's origin. Zero is valid
for an eye-local origin only when its relation to the display is known. Vendor
conventions also differ: Tobii UCS is centred on the tracker front surface,
with user-right/up/toward-user axes and millimetre units~\cite{tobii}. Pupil's
scene-camera frame and individual eye-camera frames are distinct~\cite{pupilcoords}.
The adapters retain these identities and convert metric units explicitly.

\subsection{Rigid transformations: points versus directions}
The implementation accepts a row-major $3\times3$ proper rotation $R_{BA}$ and
translation $t_{BA}$ in metres:
\begin{equation}
 T_{BA}=\begin{bmatrix}R_{BA}&t_{BA}\\0^T&1\end{bmatrix},\qquad
 p_B=R_{BA}p_A+t_{BA}.
 \label{eq:rigid}
\end{equation}
Here $t_{BA}$ is the source origin expressed in the target frame. The rotation
must satisfy $R^TR=I$ and $\det R=+1$; reflections, scaling and shear are rejected.
The helpers distinguish ray origins and directions:
\begin{equation}
 O_B=R_{BA}O_A+t_{BA},\qquad D_B=R_{BA}D_A.
 \label{eq:raytransform}
\end{equation}
Translation must not be applied to a direction, whose homogeneous coordinate is
zero. Inversion gives $R_{AB}=R_{BA}^T$ and $t_{AB}=-R_{BA}^Tt_{BA}$.

OpenCV extrinsics map world coordinates into camera coordinates,
$p_C=R_{CW}p_W+t_{CW}$~\cite{opencv}. Consequently the camera's world position is
\begin{equation}
 C_W=-R_{CW}^Tt_{CW},
 \label{eq:cameracentre}
\end{equation}
not $t_{CW}$. Eye origins must be transformed independently. A display-mounted
camera may observe eyes at positive camera $z$ while their gaze directions point
back toward the display with negative $z$; this is geometrically valid. The
\code{transformRay} and \code{transformPlane} helpers check named source frames,
return new values, and require the eye origin explicitly. Python provides the
same operations with snake-case names.

An eye-local ray with origin zero has $O_C^e=t_{CE_e}$ and
$D_C^e=R_{CE_e}D_{E_e}$, independently for $e\in\{L,R\}$. Its measured
registration supplies the nonzero camera-frame eye origin.

A plane's top-left point transforms with $R$ and $t$, while its right/down axes
transform with $R$ only. A transformed plane remains marked static only if both
the original plane and transformation explicitly declare time independence.
Applications retain the original ray, calibration identifier, transform and pose
time in sample metadata to preserve conversion provenance.

\subsection{Screen plane and forward intersection}
A registered active rectangle has top-left $P$, orthonormal right/down axes $u,v$
and physical width/height $w_m,h_m$. Its local-to-reference frame is
\begin{equation}
 T_{WS}=\begin{bmatrix}u&v&u\times v&P\\0&0&0&1\end{bmatrix}.
\end{equation}
A marker-board pose may locate the marker centre rather than the active panel
corner. A separately measured registration is then required:
$T_{CS}=T_{CM}T_{MS}$. The host fits a rigid pose to the known rectangle and
supplies its physical dimensions; noisy corner differences do not automatically
form an orthonormal screen basis.

For a user-right/up/toward-user reference, $u=(1,0,0)$ and $v=(0,-1,0)$, so the
screen-local positive normal points behind the front face. Its sign does not
impose a sign restriction on a valid gaze direction.

Normalize the nonzero direction to $d=D/\|D\|$. For $n=u\times v$, the crossing is
\begin{equation}
 \lambda=\frac{(P-O)\cdot n}{d\cdot n},\qquad Q=O+\lambda d.
 \label{eq:intersection}
\end{equation}
A valid forward crossing requires $\lambda>0$. Reversing $n$ changes numerator
and denominator together, preserving $\lambda$; a negative denominator alone is
not a reason to reject the ray. Zero directions, $|d\cdot n|<10^{-9}$,
non-positive distance and non-finite results are rejected. Robust direction
normalization avoids overflow for very large or small vector magnitudes.
The reported distance is measured from the eye, rather than camera depth.

The normalized crossing within the plane rectangle is
\begin{equation}
 \alpha=\frac{(Q-P)\cdot u}{w_m},\qquad
 \beta=\frac{(Q-P)\cdot v}{h_m}.
 \label{eq:screenfraction}
\end{equation}
The operation is a two-sided geometric crossing. For an opaque panel with a
known front-facing right/down basis, $(O-P)\cdot(u\times v)<0$ places the eye in
front. The host supplies front-facing and occlusion visibility and records inactive
surfaces explicitly.

The infinite-plane crossing and the active rectangle are separate tests:
$\alpha,\beta\in[0,1]$ identifies the finite rectangle. Off-display intersections
are retained and flagged, including when an oversized application window would
contain them. A successful aligned 3D hit records its metric frame ID as well as
its position and eye-to-screen distance.

\begin{figure*}[t]
\includegraphics[width=\textwidth]{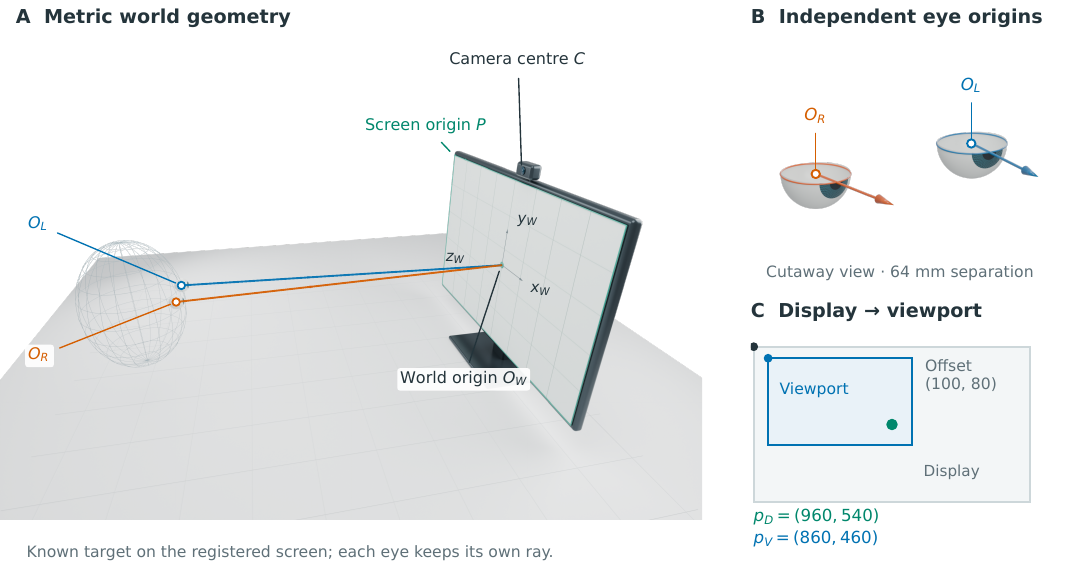}
\caption{Independent eyes retain separate origins. (A) A procedurally rendered metric scene separates the camera centre $C$, active-panel origin $P$, world origin $O_W$ and two eye origins $O_L,O_R$. Both rays independently meet the known centre target in this fixture. (B) A magnified cutaway makes the distinct eye centres visible; their separation is 64\,mm. (C) The same screen hit maps from $(960,540)$ in the full display to $(860,460)$ in the offset viewport. Eye anatomy and viewing perspective are illustrative; labelled origins and ray endpoints follow the shared numeric fixture.}
\Description{A high-resolution three-dimensional scene shows a wire head reference, separate eye models, blue and orange rays, a physical screen and a calibrated camera above it. A cutaway detail exposes each eye centre. A separate diagram subtracts the viewport offset from full-display coordinates.}
\label{fig:geometry}
\end{figure*}

\subsection{Display, viewport and content coordinates}
The physical rectangle represented by a plane and the logical viewport define
distinct coordinate domains. If the plane describes the
\emph{full active display}, with logical dimensions $W_D,H_D$, then
\begin{equation}
 p_D=(W_D\alpha,H_D\beta),\qquad p_V=p_D-(l,t),
 \label{eq:displayviewport}
\end{equation}
where $(l,t)$ is the viewport's top-left in display coordinates. This conversion
is selected by \code{planeSpace: display} and requires explicit display layout.
It matches the normalized-display PoG path.

If the plane instead describes the physical \emph{viewport subrectangle}, then
\code{planeSpace: viewport} gives $p_V=(W_V\alpha,H_V\beta)$ without subtracting
the offset a second time. For an axis-aligned crop, the equivalent viewport plane
can be constructed as
\begin{align}
 P_V&=P_D+u\,w_m\frac{l}{W_D}+v\,h_m\frac{t}{H_D},\\
 w_m^V&=w_m\frac{W_V}{W_D},\qquad h_m^V=h_m\frac{H_V}{H_D}.
 \label{eq:viewportplane}
\end{align}
The two paths are equivalent when configured consistently. An ambiguous plane
extent is rejected when the recorded viewport differs from the full display.
These offset formulas assume parallel viewport/display axes. Outer application
transforms must be resolved by the host; rotating the rendered content is handled
separately by its affine matrix.

The content-to-viewport transform is
\begin{equation}
 M=\begin{bmatrix}a&c&e\\b&d&f\\0&0&1\end{bmatrix},\qquad
 \widetilde p_I=M^{-1}\widetilde p_V.
\end{equation}
It includes intrinsic scaling, letterboxing, pivot translation and content
rotation. Each accepted frame caches the inverse; scale-normalized conditioning
checks reject singular transforms while permitting small, well-conditioned
scales. Device pixel ratio is metadata, not an extra factor in
Equation~\ref{eq:displayviewport}. Device-pixel measurements are normalized using
their source resolution before conversion into logical units.

Canonical UI coordinates describe continuous rectangle edges from $(0,0)$ to
$(W,H)$, not integer array indices. Pixel-centre conventions must be converted
once when required by a source. Bounds classification allows arithmetic residuals
of 64 machine epsilons scaled by the coordinate extent, without changing the
stored coordinates.

\subsection{A numerical origin and viewport check}
The shared analytic fixture uses a $0.53\times0.33$\,m panel centred at $O_W$,
with $P_W=(-0.265,0.165,0)$ and camera centre
$C_W=(0.04,0.19,0.015)$\,m. It deliberately places the camera away from both panel
and eye origins. With $R_{CW}=\mathrm{diag}(-1,-1,1)$,
$t_{CW}=(0.04,0.19,-0.015)$\,m. The left eye at
$O_W^L=(-0.032,0,0.6)$ becomes $O_C^L=(0.072,0.19,0.585)$.
A centre-directed $D_C^L=(-0.032,0,-0.6)$ transforms to
$D_W^L=(0.032,0,-0.6)$ and intersects at $Q_W=(0,0,0)$.
The right eye is checked independently at $O_W^R=(0.032,0,0.6)$.

For a $1920\times1080$ logical display and $1000\times600$ viewport at
$(100,80)$, both eyes yield $p_V=(860,460)$. Scaling the full plane directly to
viewport dimensions would instead yield $(500,300)$, illustrating why the
registered rectangle must be explicit. With $M=\mathrm{diag}(0.5,0.5,1)$, the content point is
$(1720,920)$. This independent fixture checks origin translation, axis signs,
units and viewport offsets.

\subsection{Intrinsics and time-dependent geometry}
For undistorted pinhole image coordinates $\tilde q=(u_{img},v_{img},1)^T$,
\begin{equation}
 Z_C\tilde q=Kp_C,\qquad
 K=\begin{bmatrix}f_x&0&c_x\\0&f_y&c_y\\0&0&1\end{bmatrix}.
\end{equation}
The principal point $(c_x,c_y)$ is in image pixels and differs from the optical
centre $(0,0,0)_C$. Camera intrinsics do not replace a measured gaze origin or
screen registration. A pupil image point
back-projects to a camera viewing ray, not automatically the visual axis of the
eye. A calibrated eye model supplies that relationship. Image resizing, cropping
and distortion handling must follow the calibration convention; for an affine
image-coordinate change $H$, the corresponding intrinsic mapping is $K'=HK$.
A mirrored preview must be resolved explicitly, because a single-axis reflection
is not a proper 3D rotation. Moving, scaling and rotating the content modify $M$
while camera intrinsics remain fixed.

For a moving phone, both ray conversion and screen pose must refer to the relevant
capture time. Empirical work on mobile interactions identifies head distance,
head pose and device orientation as factors associated with 2D gaze-estimation
error~\cite{motiongaze}. The session uses the selected presentation's recorded
pose and checks its age. The pose-age threshold limits temporal staleness;
spatial error also depends on the intervening motion. Orientation changes update
layout epochs and physical axes/dimensions. In the simulation, a panel's physical
width and height swap with display orientation. The desktop fixture crops its
viewport while retaining the active panel, top-left origin and metric pixel
pitch. Physical dimensions are configurable.

\subsection{Content translation, scaling and rotation}
The content layer may be an image, a fixed-layout text page or a group with a
stable intrinsic coordinate system. Its top-left origin remains fixed in content
coordinates while the layer moves within a clipped viewport. Moving or panning
denotes content translation in that viewport. The interaction controller uses
the similarity-transform subset of the affine mapping above. In the viewport's
right/down axes, positive $\theta$ is clockwise:
\begin{equation}
 M=\begin{bmatrix}
 s\cos\theta&-s\sin\theta&t_x\\
 s\sin\theta&s\cos\theta&t_y\\0&0&1
 \end{bmatrix},\qquad p_V=sR(\theta)p_I+t.
 \label{eq:contentrotation}
\end{equation}
Here $s>0$, and $t$ is the viewport position of the intrinsic origin. The
renderer uses a top-left transform origin; an additional CSS-centred origin
would change this mapping. Content rotation leaves the calibrated metric screen
plane unchanged. Both PoG and screen-ray intersections use the inverse of the
matrix selected at capture time.

For an initial viewport anchor $a$, let $q=s^{-1}R(-\theta)(a-t)$. Moving the
anchor to $b$, scaling by $f$ and rotating by $\delta$ gives
\begin{equation}
 s'=\operatorname{clamp}(sf,s_{\min},s_{\max}),\quad
 \theta'=\theta+\delta,\quad
 t'=b-s'R(\theta')q.
 \label{eq:anchoredrotation}
\end{equation}
Orientations are stored modulo $2\pi$. Thus $q$ stays under the new anchor
before boundary constraints. A two-contact
gesture derives $a,b$ from the initial/current midpoints, $f$ from their distance
ratio and $\delta$ from the unwrapped angular change. Scale, rotation and movement
are applied together before bounding once. Near-coincident contacts suspend
scale and angle changes and establish a new baseline on separation; lifting one
contact rebases to one-finger movement. Desktop users can drag in a rotation mode
or use bracket keys for $15^\circ$ steps. The API accepts radians and movement in
viewport logical pixels.

Two boundary policies serve different tasks. Free movement permits repositioning
at fit scale. Bounded movement clamps the axis-aligned envelope of all four
rotated corners and centres an axis when that envelope is smaller than the
viewport; it does not guarantee coverage of every viewport corner. Clipping can
expose blank space, so outside-content flags remain part of gaze interpretation.
The core controller defaults to bounded movement; the browser helper defaults
to free movement. Reset restores zero rotation, centred content and the original
unrotated fit.
Independently animated children, text reflow and occlusion need additional host
state.

\subsection{Observation identity and optional pairing}
Observation identity includes source, clock ID and epoch, eye, representation
and sample ID. The same physical capture can thus carry left/right and PoG/ray
records without collision. Optional capture and calibration identifiers retain
further provenance. Combined estimates retain their source identity.
Duplicate protection covers every pending observation as well as a bounded
history of recent identifiers. An identifier older than both windows can be
accepted again; callers must therefore issue stable, unique sample identifiers.

For analyses that need matched eyes, an offline helper performs chronological,
one-to-one pairing under a caller-specified maximum skew, defaulting to 5\,ms.
It considers only usable observations with matching source, representation,
clock identity/epoch, surface/epoch, content identity and calibration. Unmatched observations are
returned explicitly. Pairing is chronological and greedy, with each observation
used at most once. Streams with different clock identities or epochs remain
separate; downstream analyses can apply their own fusion policy.

\section{Adapters, diagnostics and developer contract}
\subsection{SDK-independent normalization}
Both language implementations expose generic model, Tobii Pro dictionary,
EyeLink bridge and Pupil Core adapters. A generic model adapter supports nested
field paths, explicit timestamp units, display-pixel normalization and metric
origin conversion. Model inference and tensor transfer remain outside the core.
A new adapter can be a pure function producing the shared JSON schema and
structured warnings.

Tobii normalization preserves per-eye validity and normalized display points;
optional rays are defined from the vendor origin to the reported display point,
with millimetres converted to metres~\cite{tobii}. Confidence remains null when
only validity is provided. The EyeLink bridge consumes serialized per-eye pixel
records and millisecond device timestamps; a Python helper extracts this bridge
record from a newly received PyLink sample~\cite{eyelink}. Hosts install the
vendor SDK separately.

Pupil normalization preserves individual base-sample timestamps and deduplicates
reused eye observations within a bounded history. Scene-camera coordinates require an explicit calibrated homography or
registered surface record to become screen PoG. Homographies are normalized
internally by coefficient magnitude and checked for rank loss before projection;
the supplied coefficients remain in the observation metadata. Right/left IDs, bottom-origin coordinates and millimetre eye
centres follow the vendor contract~\cite{pupil}. Mapping timestamp skew is
retained and checked. Synthetic protocol fixtures verify these conversions.

\subsection{Diagnostics as integration feedback}
A source descriptor declares adapter, eye set, tracking mode, expected cadence
and timestamp provenance. Expected cadence does not resample observations.
Diagnostics estimate rates per source, eye, representation and clock epoch
using bounded windows. They expose gaps, out-of-order delivery, rate deviations,
missing history, uncertain clocks and unavailable geometry. Observers receive
the first occurrence for each diagnostic context while the report retains counts
and most recent occurrence times. An observer exception is recorded without
interrupting acquisition.

Prediction reliability is distinct from clock and presentation uncertainty.
Factor-Informed Uncertainty Distillation (FIUD) learns an image-quality-related
error-ranking signal for selective gaze prediction~\cite{fiud}. Hosts preserve
such source-specific scores and their semantics in metadata. Scalar confidence
uses $[0,1]$, clock bounds use milliseconds, and \code{confidence=null} records
the absence of a suitable scalar confidence.

A per-observation \code{usable} flag and reason list remain the primary quality
contract. Informational conditions, such as unavailable scalar confidence, can
coexist with usable geometry. Receipt-only timestamps, blinks, missing history
or ambiguous presentation make content attention unusable. Raw measurements
remain available for a different downstream analysis that states its own policy.

\subsection{Human interaction and host responsibilities}
The controller anchors wheel zoom at the pointer, distinguishes drag from
selection-box zoom, supports keyboard reset and cancels an active gesture when
another view command takes over. Intervening view commands also break touch
double-tap sequences. Touch interaction combines pinch scale, twist rotation
and midpoint translation; releasing one contact transitions to pan without a
jump. Double tap, cancellation, resize, orientation change and background/resume
are explicit cases. Browser handling follows pointer-event ownership and
cancellation semantics~\cite{pointerevents}; it avoids capturing keys from
embedded editable controls.

A convenience browser entry point, \code{createGazeSurface}, attaches one content
layer to a viewport and handles input, CSS transforms, resize, lifecycle records
and teardown. Exclusive ownership of the viewport, content layer and session
prevents competing render loops. A runnable example groups an illustration with ordinary HTML text.
Its controller exposes \code{rotate}, \code{move} and \code{reset}; the same
operations are available in Python. The helper records \code{performance.now()}
after applying the CSS matrix and labels the snapshot \code{render-callback}.
This timestamp estimates presentation; hosts with measured display-onset times
can supply them through the core presentation interface as \code{display-feedback}.
The helper preserves capture context for later tracker delivery. The host
supplies capture timestamps, source clocks and calibrated 3D geometry.

The lower-level browser adapter records application input, while the host records what was
rendered. Native Python applications can feed the same controller logic from
GUI callbacks. Both cores are synchronous; applications serialize rendering and
SDK callbacks through a single session owner. Hosts can record kinetic scrolling
or animation through the same presentation-snapshot interface.

\section{Verification and synthetic evaluation}
\subsection{Audit strategy and regression coverage}
Regression coverage spans geometry, event ordering, browser input, recording,
replay and package boundaries. Tests check surface-specific frame selection,
gesture interruption, conditioned matrix inversion, transactional record
validation, future-time quarantine and complete replay sequences. Further cases
check content-aware eye pairing, homography scale invariance, DOM ownership and
strict publication flags. Shared fixtures exercise eye identity, source adapters,
receipt-time exclusion, nullable confidence and clock boundaries in both languages.

Independent geometry fixtures cover camera/eye origins,
full-display versus cropped-viewport mapping, per-eye Tobii UCS offsets and
non-symmetric rotations. Both languages additionally test 100 arbitrary rigid
frame changes, inverse transformations, reflected/scaled matrices, direction
magnitudes spanning $10^{-200}$--$10^{200}$, dynamic-pose provenance and physical
panel dimensions across orientation changes. Five native geometry fixture
outputs are compared directly between implementations. These fixtures are
separate from the 86-configuration matrix below.

Strict TypeScript compilation generates public declarations from the executable
source. Consumer tests check exports and validity-dependent measurement types.
Python tests exercise the independent implementation and validate normalized
fixtures against JSON Schema. Release checks inspect imports, package contents,
license consistency and shared fixtures.

\subsection{Interaction scenarios and configuration matrix}
\paragraph{Interaction scenarios.}
Desktop and mobile scenarios each last nine seconds at 60\,Hz display and
120\,Hz gaze, repeated with seeds 1, 41 and 90210. Desktop actions include wheel
zoom, free movement, rotation, marquee selection, cancellation, reset and resize. Mobile actions
include pinch in/out, two-finger twist, moving midpoint, pinch-to-pan transition, double tap,
orientation and suspension. Attention policies include content-landmark tracking,
screen-fixed attention during pan, scanning and reading-like fixation steps.
Timing and attention trajectories are scripted test inputs. The moving-phone
fixture holds pose between recorded frames.

\paragraph{Rate and context matrix.}
A second family separates frequency sensitivity from context coverage. Its
78-case baseline includes 42 controlled cells: six display rates (30, 60, 90, 120, 144 and
240\,Hz) crossed with seven gaze rates per eye (30, 60, 120, 250, 600, 1,000 and
2,000\,Hz). It fixes a $1280\times720$ viewport, 240\,Hz input and independent
binocular acquisition. A further 36 cases cross nine viewport configurations
with left monocular, right monocular, independent binocular and combined modes.
These context cases vary input rate, device pixel ratio, orientation and clock
configuration together to exercise integration conditions.

The nine initial viewports range from $320\times568$ to $3840\times2160$, including
portrait, landscape, tablet and ultrawide layouts. Context input rates range
from 30 to 1,000\,Hz. Independent context eyes use 600 and 120\,Hz and separate
clock mappings. Each case lasts 800\,ms with seed 41. Inputs are coalesced into
rendered frames. Ordinary delivery delay is 28--63\,ms, with an additional
120\,ms on selected captures. A blink interval occupies 46--50\% of the trace.
Uniform per-axis perturbation of $\pm0.35$ logical pixels supplies source noise.

\paragraph{Combined content motion.}
Eight further cases combine translation, scaling and rotation in
$390\times844$ and $1920\times1080$ viewports with the four eye modes.
Mobile/desktop configurations use 90/144\,Hz presentation and 125/1,000\,Hz input,
with 600\,Hz primary and 120\,Hz right-eye sampling where applicable.
The rotation reaches $\pm0.8$\,rad; the content centre moves by up to 12\% of
viewport width and 10\% of height while scale varies. These cases retain the
800\,ms duration, seed, noise and delivery model above; mobile cases also change
display orientation. Together with the baseline, they form 86 configurations.

Across both parts of the matrix, PoG and ray observations originate from the
same perturbed viewport target.
Reconstruction error is measured against that perturbed target using the known
renderer coefficients and expressed in logical viewport pixels. This separates
source noise from the residual introduced by reconstruction and tests consistency
between the two representations.

\begin{figure*}[t]
\centering\includegraphics[width=\textwidth]{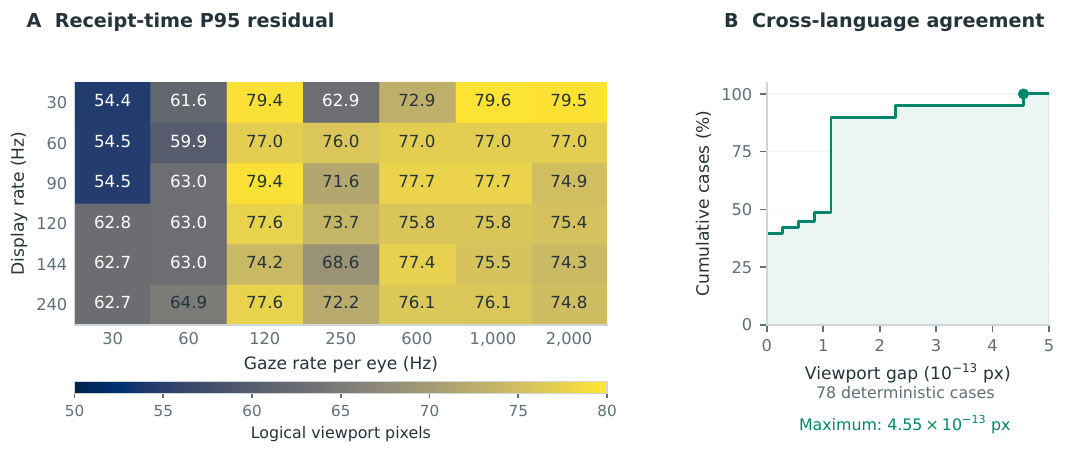}
\caption{Controlled residuals and implementation agreement for the 78-case baseline. (A) Receipt-time baseline P95 residual for the 42 rate cells at fixed $1280\times720$ viewport and 240\,Hz input. (B) Empirical cumulative distribution of the maximum Python--TypeScript viewport discrepancy in each case, including exact-zero cases. The largest gap is $4.55\times10^{-13}$ logical pixels. All cases use deterministic synthetic inputs.}
\Description{A six-by-seven heatmap shows receipt-time residuals by display and gaze frequency. A cumulative plot shows per-case maximum Python versus TypeScript viewport discrepancies, all below 4.55 times ten to the minus thirteen logical pixels.}
\label{fig:validation}
\end{figure*}

\subsection{Cross-language conformance and results}
The test driver serializes identical events for both implementations and compares
all aligned records and diagnostic reports. Keys, labels, frame identities and
flags must match exactly. Numeric comparison uses absolute tolerance $10^{-8}$
plus relative tolerance $10^{-12}$; the largest observed differences are much
smaller (Table~\ref{tab:results}). The suite additionally compares ten source
adapter fixtures and checks exact replay of derived alignment within the same
implementation. Python-native experiment generation is exercised separately.

Across the 78 baseline cases, all 107,070 expected observations are received, pending
buffers drain, and every capture-frame selection matches the independent
synthetic reference. Maximum reconstruction residual is
$7.85\times10^{-13}$ logical pixels. Maximum Python--TypeScript viewport
disagreement is $4.55\times10^{-13}$ pixels; mapped capture times agree at the
reported precision. Of the received observations, 102,768 (95.98\%) produce
usable content coordinates. Reconstruction residuals are computed on these
mapped observations against their known synthetic targets.

The receipt-time baseline's P95 residual ranges from 54.4 to 79.6 logical pixels
across the controlled cells (Figure~\ref{fig:validation}A). This range belongs to
the specified manipulation trace, viewport and delays. Raising gaze rate alone
leaves the delivery-time association error in place. Frequency comparisons use
the controlled cells; the context cases vary dimensions and motion together.

\paragraph{Combined-motion results.}
The eight combined-motion cases receive all 6,516 expected observations, of
which 6,256 (96.01\%) yield usable content coordinates. Every capture-frame
choice matches the synthetic reference, pending buffers drain, and replay is
exact. Maximum mapped reconstruction residual is $8.49\times10^{-13}$ logical
pixels; maximum Python--TypeScript viewport disagreement is
$2.27\times10^{-13}$ pixels. Table~\ref{tab:results} reports these results
alongside the baseline. Across all 86 configurations, 113,586 observations are
received and the largest viewport disagreement remains
$4.55\times10^{-13}$ pixels.

\begin{table}[t]
\caption{Numerical consistency for the 78-case rate/context baseline and eight combined-motion cases. Spatial residuals use logical viewport pixels or content units, as indicated.}
\label{tab:results}\small
\begin{tabularx}{\columnwidth}{@{}Yrrl@{}}
\toprule
\textbf{Check} & \textbf{Baseline} & \textbf{Motion} & \textbf{Unit} \\
\midrule
Received observations & 107,070 & 6,516 & obs. \\
Usable observations & 102,768 & 6,256 & obs. \\
Usable coverage & 95.98 & 96.01 & \% \\
Frame mismatches & 0 & 0 & obs. \\
Exact replay & 78/78 & 8/8 & cases \\
Pending after drain & 0 & 0 & obs. \\
\addlinespace[3pt]
\multicolumn{4}{@{}l}{\textit{Maximum numerical differences}} \\
\addlinespace[2pt]
Reconstruction residual & $7.85\times10^{-13}$ & $8.49\times10^{-13}$ & px \\
Python--TS viewport & $4.55\times10^{-13}$ & $2.27\times10^{-13}$ & px \\
Python--TS content & $4.55\times10^{-13}$ & $5.08\times10^{-13}$ & units \\
Python--TS capture time & 0 & 0 & ms \\
\bottomrule
\end{tabularx}

\end{table}

\section{Reproducibility and distribution}
The repository contains strict TypeScript source, Python source, JSON schemas,
synthetic fixtures, regression tests, a local interaction lab and figure scripts.
The two libraries have no runtime dependencies. The visual assets use a separate
procedural figure pipeline; an editable Blender scene and projected annotation
anchors reproduce the 3D geometry figure. The TypeScript distribution contains
executable ES modules, generated declarations and source; the Python distribution
contains a wheel and source archive. Clean installation tests run outside the
checkout, including a wheel rebuilt from the source distribution.

Schema 2.1 records the implementation version, plane extent, metric hit frame,
source descriptors, clock
mappings, configuration, raw event sequence, retention losses and derived output.
Exact replay rejects incomplete or incompatible logs, including earlier
implementation versions; recordings are never silently reinterpreted under
changed projection semantics. Default in-memory limits
are explicit: 7,200 frames, 100,000 raw/derived records and 4,096 pending
observations. Long sessions require persistence before rollover.
Python raw-log storage uses a deque to avoid shifting the retained history on
each insertion. Its public snapshots and JSON exports remain ordered lists.
Other bounded arrays retain front-removal costs; the host manages persistence
and source backpressure.

The full matrix can be reproduced with the following source-checkout commands:
\begin{lstlisting}
npm run test:conformance
node tools/paper-data.mjs
.venv/bin/python tools/paper_figures.py
\end{lstlisting}
Figure generation additionally requires the pinned plotting dependencies listed
in the paper build guide. The reported local run used Node.js 22.16.0 and Python
3.12.14. Continuous integration is configured across Node 22/24/26 and Python
3.10/3.12/3.14 on Linux, with Node 24 and Python 3.12 suites also passing on
Windows and macOS. The aggregate JSON data preserve every configuration and result.

GazeSync is distributed through \url{https://github.com/GazeLei/GazeSync} under
the GPL-3.0-only license. The repository provides both implementations,
reproducible simulations, validation data and manuscript source, with installation
instructions for the Python and TypeScript artifacts. Machine-readable citation
metadata identifies the original GazeSync paper and this technical report.

\section{Limitations}
The evaluation isolates temporal association and coordinate reconstruction using
synthetic trajectories and supplied calibration. Its residuals measure software
consistency; device-level accuracy also depends on gaze estimation, exposure and
display timing, clock calibration, and camera-to-screen registration. Moving
displays require pose measurements aligned with capture time, since pose age
alone does not bound motion error.

The scenarios cover scripted interaction and attention patterns. Participant and
device studies are needed to assess task-specific attention, adapter behavior
across SDKs, and mobile-browser interaction. These studies should report spatial
error together with usable coverage and per-eye dropout, using assessment targets
separate from calibration. Longer recordings should characterize drift, memory
use and latency under the host's persistence and backpressure policy. The present
recorder retains bounded in-memory histories, so sustained acquisition requires
external storage before rollover.

\section{Conclusion}
GazeSync reconstructs content-relative gaze while users move, zoom and rotate
images, fixed-layout text and grouped content on desktop or mobile. It joins
capture-time observations to recorded content transforms. The shared
Python and TypeScript contract preserves independent eye channels, coordinate
frames and quality decisions through acquisition and replay. Analytic fixtures
and synthetic experiments verify frame selection and coordinate reconstruction
across acquisition rates, viewport sizes and combined content manipulations.
The GitHub distribution provides
researchers with the implementation, adapters and reproducible tests for
instrumenting their own applications.

\end{document}